\documentclass[aps,pra,twocolumn,superscriptaddress,amsmath,amssymb,floatfix]{revtex4-2}

\usepackage{graphicx}
\usepackage{xcolor}
\usepackage[colorlinks=true,linkcolor=blue,citecolor=blue,urlcolor=blue]{hyperref}

\newif\ifshownotes
\shownotestrue   

\newcommand{\nth}{n_{\mathrm{th}}}

\begin{document}

\title{Spectral and statistical properties of a non-Markovian optomechanical system}

\author{Daksh K. Sambhare}
\email{d.sambhare@iitg.ac.in}
\author{Amarendra K. Sarma}
\affiliation{Department of Physics, Indian Institute of Technology Guwahati, Guwahati 781039, Assam, India}


\begin{abstract}
We investigate the effects of reservoir memory on the spectral and steady-state properties of a linearized cavity optomechanical system coupled to a non-Markovian mechanical bath. We have used the method of pseudomode embedding to represent the system coupled to Lorentzian spectral density centred at the mechanical eigenfrequency and to represent it into three mode drift matrix. Eliminating pseudomode gives frequency-dependent self-energy which explains the memory-induced corrections to the Markovian second-order EP. From the spectral analysis, we have obtained the conditions for second- and third-order exceptional points (EPs) analytically and studied distinct scaling behaviour of the Petermann factor. A comparison with a super-Ohmic bath shows that the occurrence and location of these EPs depend on the spectral structure of the mechanical reservoirs. We further investigate the statistical properties of the system in its steady state, for which we have obtained an expression for the mechanical phonon occupation. Under the rotating-wave approximation, the resonant Lorentzian bath allows the occupation to decrease below the Markovian cooling limit due to the reduced thermal excitation of the hybridized optomechanical modes. Overall, this work establish a connection between the spectral structure of the reservoir, the degeneracies of the system and its steady state.
\end{abstract}

\maketitle

\section{Introduction}
\label{sec:intro}

Generally, Non-Hermitian operators describe the effective dynamics of Open quantum systems~\cite{Breuer2002,Gardiner2004,Carmichael1993}. One of the interesting features of such systems is
the occurrence of exceptional points (EPs). EPs occur when
two or more eigenvalues coalesce along with their
corresponding eigenvectors~\cite{Kato1966,Heiss2012,Berry2004}.
Near an EP of order $n$, the eigenvalue splitting
under a small perturbation $\epsilon$ is
proportional to $|\epsilon|^{1/n}$, making these
degeneracies interesting in the study of
non-Hermitian systems~\cite{ElGanainy2018,Miri2019,Ozdemir2019,Ashida2020}.
In the open quantum systems, one can distinguish between
the EPs of the effective non-Hermitian Hamiltonian
and those of the Liouvillian, which also accounts
for the quantum jumps~\cite{Minganti2019,Minganti2020}.
For linear bosonic systems, the occurrence of EPs can be studied through the spectral
properties of the drift matrix~\cite{Prosen2010,Arkhipov2020,Perina2022}.
Recent developments have also extended the study of EPs
to non-Markovian open quantum systems using the
method of pseudomode embedding or Heirarchial equation of modes~\cite{Lin2025}.
The occurrence of such EPs has also been demonstrated
experimentally in superconducting circuits~\cite{Zhang2025},
while reservoir memory has been shown to allow
for EPs of higher orders~\cite{Lin2025,Shen2025,Sergeev2026}.

We consider Cavity optomechanical systems to study these effects, where the optical
field inside a cavity interacts with the mechanical
motion of a mirror through radiation
pressure~\cite{Aspelmeyer2014}.
Recently, Ghosh et.al.~\cite{GB2026}
studied the effects of non-Markovian mechanical
dissipation on the second-order exceptional point
(EP2) of an optomechanical system. By considering
a super-Ohmic mechanical bath, they explained how a
reservoir memory introduces corrections to the
conditions required to reach the EP2.
However, as per our knowledge, a combined
study of the exceptional points and the steady
state of an optomechanical system coupled
to a resonant Lorentzian mechanical bath using
the pseudomode framework has not been established.
In this work, we consider this bath, whose
spectral density is centred at the mechanical
eigenfrequency, and study its effects on both
the spectral and statistical properties of the optomechanical system.

Consequently, to study statistical properties of the system,
we consider the expected phonon occupation of the
mechanical mode in the steady
state. In sideband cooling regime, the mechanical
excitations are transferred to the cavity and
then removed through optical decay.
This leads to the reduction of the phonon occupation and this helps us in preparing
mechanical oscillators close to their quantum
ground state~\cite{WilsonRae2007,Marquardt2007,Teufel2011,Chan2011}.
Although the mechanical dissipation is generally
considered to be Markovian, non-Markovian behaviour
has been observed experimentally in micromechanical
oscillators~\cite{Groeblacher2015}.
The effects of reservoir memory on optomechanical
cooling have also been studied in
Refs.~\cite{Zhang2016,Triana2016}, where cooling
below the Markovian limit has been demonstrated
from the time-dependent dynamics~\cite{Zhang2016}.
Here, we study this behaviour in the steady
state and compare the different mechanical
reservoirs at the same damping scale.

Using the method of pseudomode embedding, we have
represented the resonant Lorentzian bath by a single pseudomode, leading to a three mode model
described by a time independent master equation.
By eliminating the pseudomode, we have obtained a
frequency-dependent self-energy which enters both
the eigenvalue problem and the dynamical response
of the system. Through spectral analysis, we have
derived the conditions for the EP2s analytically
and shown that the reservoir memory reduces the
coupling required to reach the cavity--mechanical
EP2, while the detuning remains at its Markovian
value. Furthermore, for a narrow Lorentzian bath,
we have identified an EP3 without the introduction
of gain. These EPs have been further characterized
using the Petermann factor. In contrast, for the
super-Ohmic bath, the detuning needs to be corrected
to reach the EP2, and no EP3 is found in the
parameter regime considered. We have also derived
an analytical expression for the mechanical phonon
occupation in the steady state.
Unlike the flat mechanical bath, the resonant
Lorentzian bath does not exhibit a finite cooling
floor within our model, and we have obtained a
$G^{-2}$ dependence of the normalized phonon
occupation in the strong coupling limit. This
behaviour has been explained from the spectral
density of the mechanical bath at the frequencies
of the hybridized optomechanical modes. Both the
spectral and steady-state analyses have been
carried out within the rotating-wave approximation, and hence the asymptotic cooling behaviour
cannot be extended to large couplings.

The EP3 obtained in this work extends the result
of Ref.~\cite{Lin2025} for two lossless modes to
a system with finite optical dissipation. Unlike
the super-Ohmic reservoir considered in
Ref.~\cite{GB2026}, we have studied a reservoir
whose spectral structure is resonant with the
mechanical mode. We have also considered its
effects on the steady state,
where the spectral degeneracies can be studied using
the same reservoir self-energy.

The paper is organized as follows. In
Sec.~\ref{sec:model}, we introduce the theoretical
model and the different spectral densities of
the mechanical bath. In Sec.~\ref{sec:pseudomode},
we describe the pseudomode embedding and obtain
the self-energy associated with the mechanical
reservoir. Section~\ref{sec:EP} describes the
spectral properties, where we
study the occurrence of Eps
and their characterization using the Petermann
factor. In Sec.~\ref{sec:cooling}, we study the
steady state of the system and
the effects of reservoir memory on mechanical
cooling. Finally, we discuss our conclusions
in Sec.~\ref{sec:conclusion}. Overall, our work aims to understand how a non-Markovian bath
mold the spectral eigenvalue and cooling properties of an open quantum system,
using cavity optomechanics as a physical model.
The detailed derivations
are provided in Appendixes~\ref{app:bath}--\ref{app:cooling}.

\section{Model and structured reservoirs}
\label{sec:model}

\begin{figure}[t]
\centering
\includegraphics[width=\columnwidth]{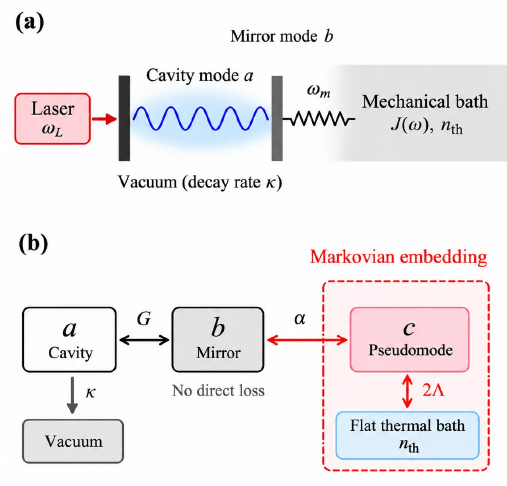}
\caption{(a) The system coupled to mechanical bath. A laser of frequency $\omega_L$ drives a cavity mode $a$ and one mirror vibrates as the mechanical mode $b$ with frequency $\omega_m$. The optical decay rate is $\kappa$, the mechanical bath is given as spectral density $J(\omega)$, the damping scale $\Gamma=J(\omega_m)$ and the thermal occupation is $\nth$. We take $\omega_m\gg\kappa,G,\Gamma$ for resolved-sideband operation. (b) The exact pseudomode picture of the resonant Lorentzian bath. The mirror is coupled to the cavity with strength $G$ and to a pseudomode $c$ with strength $\alpha=\sqrt{\Gamma\Lambda/2}$. The cavity and the pseudomode are damped, the latter by a flat thermal bath at rate $2\Lambda$.}
\label{fig:setup}
\end{figure}

To study the effects of reservoir memory, we consider a linearized optomechanical model in which the cavity is driven by a strong laser, as sketched in Fig.~\ref{fig:setup}(a). In this work, we set $\hbar=k_B=1$, and all rates are energy (population) decay rates. The resulting coupling is given by $G=g_0\sqrt{\bar n_{\mathrm{cav}}}$, where $g_0$ is the single-photon coupling and $\bar n_{\mathrm{cav}}$ is the mean number of photons in the cavity, so that $G$ grows with the laser power. In a frame rotating at the laser frequency $\omega_L$, the linearized Hamiltonian is described as
\begin{equation}
H_{\mathrm{lin}} = -\Delta\, a^\dagger a + \omega_m b^\dagger b + G\,(a+a^\dagger)(b+b^\dagger),
\label{eq:Hlin}
\end{equation}
where $a$ is the cavity mode, $b$ is the mechanical mode, $\omega_m$ is the eigenfrequency of the mechanical oscillator, and $\Delta=\omega_L-\omega_c$ is the laser detuning with $\omega_c$ as the cavity resonance frequency.

The rotating-wave approximation is applied to the linearized model in the resolved-sideband regime, with the drive near the red sideband, $\Delta\simeq-\omega_m$. This ignores the two-mode-squeezing terms $G(ab+a^\dagger b^\dagger)$ and leaves the beam-splitter interaction terms $G(a^\dagger b+ab^\dagger)$, which swap a quanta between the two modes. In the frame rotating at $\omega_m$, the Hamiltonian then reduces to (see Appendix~\ref{app:bath})
\begin{equation}
H = -(\Delta+\omega_m)\,a^\dagger a + G\,(a^\dagger b + a b^\dagger).
\label{eq:H}
\end{equation}
The detuning enters only through the combination $\Delta+\omega_m$, the drive moves away from the red sideband. On the red sideband this combination is removed, the exchange term becomes resonant, and each photon leaving the cavity carries away one phonon which further leads to cooling of mirror.

Dissipation enters through two reservoirs. The cavity mode is coupled to the optical bath, into which photons escape at the rate $\kappa$ and the mirror is coupled to its own mechanical bath. Eliminating the modes of both baths from the Heisenberg equations of motion~\cite{Gardiner1985} leads to the coupled quantum Langevin equations
\begin{align}
\dot a &= \Big(i\Delta+i\omega_m-\frac{\kappa}{2}\Big)a - iG\,b + \sqrt{\kappa}\,a_{\mathrm{in}}(t),
\label{eq:a}\\
\dot b &= -iG\,a - \int_0^t K(t-s)\, b(s)\,ds + F(t),
\label{eq:b}
\end{align}
with input noises $a_{\mathrm{in}}(t)$ and $F(t)$. Here $\kappa$ denotes the optical decay rate of cavity, whereas the mechanical damping is non-Markovian and is described by the memory kernel $K(\tau)$, the detuning term vanishes on the red sideband. The optical input is the vacuum and its fluctuations take Markovian correlations,
\begin{equation}
\langle a_{\mathrm{in}}(t)\,a_{\mathrm{in}}^\dagger(t')\rangle =\delta(t-t'),\quad \langle a_{\mathrm{in}}^\dagger(t)\, a_{\mathrm{in}}(t')\rangle=0,
\end{equation}
these correlations are valid only for optical frequencies, where the thermal occupations are negligible. In this work, the memory kernel is related to the bath spectral density $J(\omega)$ as (see Appendix~\ref{app:bath})
\begin{equation}
K(\tau)=\int\frac{d\nu}{2\pi}\,J(\omega_m+\nu)\,e^{-i\nu\tau},
\label{eq:K}
\end{equation}
where $\nu$ is the frequency measured from $\omega_m$, and the noise correlation is given by $\langle F^\dagger(t)F(t')\rangle\simeq\nth K(t'-t)$, with $\nth$ being the thermal occupation number, taken to be constant across the width of the structure of $J(\omega)$. A broad spectral density therefore is associated with the kernel described by $\delta$-function type correlation and the memoryless damping, while a narrow one retains the memory.

We consider the following models for the spectral density of the mechanical bath,
\begin{align}
&\text{flat:} && J(\omega)=\Gamma, \label{eq:Jflat}\\
&\text{Lorentzian:} && J(\omega)=\frac{\Gamma\Lambda^2}{(\omega-\omega_m)^2+\Lambda^2}, \label{eq:JLor}\\
&\text{super-Ohmic:} && J(\omega)=\Gamma\Big(1+\frac{\Omega_c^2}{\omega_m^2}\Big)\frac{\omega^2}{\omega^2+\Omega_c^2}, \label{eq:JGB}
\end{align}
where $\Lambda$ is the half-width of the Lorentzian peak, $\Omega_c$ is the cutoff frequency of the super-Ohmic profile, and $\Gamma=J(\omega_m)$ denotes the overall damping scale of the reservoir at the eigenfrequency of mechanical oscillator. The width $\Lambda$ fixes how long the bath remembers the motion of the mirror, and it is the parameter that we vary: the Lorentzian is the simplest spectral density with a finite memory time, and its kernel can be embedded exactly with a single damped mode (Sec.~\ref{sec:pseudomode}). The prefactor of the super-Ohmic profile is chosen such that it also takes the value $\Gamma$ at $\omega=\omega_m$. We kept it fixed across the three profiles, to compare baths on an equal footing. The flat profile is structureless and yields the memoryless kernel $K(\tau)=\Gamma\delta(\tau)$, which is standard Markovian damping $\Gamma/2$. The Lorentzian profile is of half-width $\Lambda$ and centred at the mechanical frequency, is the resonant reservoir studied in this work. Its kernel is a single decaying exponential of positive weight,
\begin{equation}
K_{L}(\tau)=\int\frac{d\nu}{2\pi}\,\frac{\Gamma\Lambda^2}{\nu^2+\Lambda^2}\,e^{-i\nu\tau}=\frac{\Gamma\Lambda}{2}\, e^{-\Lambda|\tau|},
\label{eq:KLor}
\end{equation}
with memory time $1/\Lambda$, and it reduces to the Markovian flat profile as $\Lambda\to\infty$. We will take $\Lambda\ll\omega_m$, so that the mechanical coupling to the reservoir may also be treated in the rotating-wave approximation. The super-Ohmic profile is given in Ref.~\cite{GB2026}, whose structure resides at $\omega=0$ rather than at the mechanical frequency. In the laboratory frame, its kernel is given by
\begin{align}
K_{\mathrm{GB}}(\tau)&=\int\frac{d\omega}{2\pi}\,J(\omega)\,e^{-i\omega\tau}\nonumber\\
&=\Gamma\Big(1+\frac{\Omega_c^2}{\omega_m^2}\Big)\Big[\delta(\tau)-\frac{\Omega_c}{2}\, e^{-\Omega_c|\tau|}\Big],
\label{eq:KGB}
\end{align}
it combines a local Markovian term with an exponentially decaying part of negative weight, and its damping scale is $J(\omega_m)=\Gamma$ by construction. Remarkably, unlike the Lorentzian profile, this reservoir also displaces the mechanical frequency by
\begin{equation}
\delta\omega_m = -\frac{\Gamma\Omega_c}{2\omega_m}.
\label{eq:shift}
\end{equation}

In all numerical results, we take $\kappa$ as the unit of rate and set
\begin{equation}
\Gamma=\kappa/40,\qquad \omega_m=5\kappa,\qquad \Omega_c=\omega_m,
\label{eq:params}
\end{equation}
while the width $\Lambda$ and the coupling $G$ are varied.

\section{Pseudomodes and self-energies}
\label{sec:pseudomode}

The memory integral in Eq.~\eqref{eq:b} makes the system hard to analyze. We utilise the method of  pseudomode embedding~\cite{Garraway1997,Dalton2001,Tamascelli2018,Pleasance2020,Lin2025}, which relies upon the exponential form of the kernel given in equation~\eqref{eq:KLor}. We add one auxiliary representative mode $c$, the pseudomode, which has the same frequency as the mirror. The pseudomode is coupled to mirror with strength $\alpha$, and decays at rate $2\Lambda$ into its own thermal bath. The pseudomode reproduces the Lorentzian bath when its coupling is (Appendix~\ref{app:pseudomode})
\begin{equation}
\alpha=\sqrt{\Gamma\Lambda/2}.
\label{eq:alpha}
\end{equation}
This leads to the following Langevian equations (see Appendix~\ref{app:pseudomode})
\begin{align}
\dot a &= \Big(i(\Delta+\omega_m)-\frac{\kappa}{2}\Big)a - iG\,b + \sqrt{\kappa}\,a_{\mathrm{in}}(t),\nonumber\\
\dot b &= -iG\,a - i\alpha\,c,\nonumber\\
\dot c &= -\Lambda\,c - i\alpha\,b + \sqrt{2\Lambda}\,\xi(t),
\label{eq:QLE}
\end{align}
where $\xi(t)$ is an effective Markovian noise that is only coupled to pseudomode, and whose correlations are described as 
\begin{align*}
\langle\xi(t)\xi^\dagger(t')\rangle&=(\nth+1)\,\delta(t-t'),\\
\langle\xi^\dagger(t)\xi(t')\rangle&=\nth\,\delta(t-t').
\end{align*}
Our work is to eliminate $c(t)$, then it reproduces the memory kernel~\eqref{eq:KLor} and the thermal noise of the Lorentzian bath. In the long time regime, the memory is therefore embedded as it is. The single pseudomode description is complete for the Lorentzian reservoir considered here at zero temperature or under the approximation that the thermal occupation $\nth$ remains constant over the spectral width $\Lambda$. When the frequency dependence of the thermal occupation becomes significant and additional pseudomodes are required~\cite{Tamascelli2019}.

Equations~\eqref{eq:QLE} take the same Langevin form as those obtained for a mechanical bath with memory in Ref.~\cite{GB2026}. Because the Lorentzian kernel has no memoryless $\delta(\tau)$ function part, the mirror has no damping or noise of its own. All mechanical damping and noise pass through the pseudomode $c$, which couples to $b$ through the Hamiltonian term $-i\alpha c$. For a flat bath the same equations reduce to a mirror damped directly at rate $\Gamma$ with white thermal noise~\cite{GB2026}. The derivation for the Lorentzian bath is given in Appendix~\ref{app:pseudomode}.

As shown in Fig.~\ref{fig:setup}(b), the three modes couples to each other and form a chain. The mirror has no direct damping connected to it. Heat of flat thermal bath enters from the pseudomode, which is held at the bath temperature, passes through the mirror, and leaves through the cavity into the cold vacuum. Casting Eqs.~\eqref{eq:QLE} in matrix form, the expectation values $v=(\langle a\rangle,\langle b\rangle,\langle c\rangle)^T$ obey $\dot v=Mv$ described using the drift matrix
\begin{equation}
M=\begin{pmatrix}
i(\Delta+\omega_m)-\kappa/2 & -iG & 0\\
-iG & 0 & -i\alpha\\
0 & -i\alpha & -\Lambda
\end{pmatrix}.
\label{eq:M}
\end{equation}
We keep the detuning free in $M$ to account for any possible shift in the EP due to the mechanical bath. On the red sideband ($\Delta=-\omega_m$), the first diagonal element of $M$ reduces to $-\kappa/2$. For an eigenvalue $\lambda_j$ of $M$, the negative real part describes the decay rate of the corresponding mode, whereas the imaginary part determines its oscillation frequency in the rotating frame. The EPs are obtained when the eigenvalues of $M$ coalesce along with their corresponding eigenvectors.

It can be seen from Eq.~\eqref{eq:M} that the thermal occupation number $\nth$ does not enter the drift matrix, and hence the EPs are temperature independent within our framework. Furthermore, for such linear bosonic systems, the spectrum of the Liouvillian is constructed from the eigenvalues of the drift matrix~\cite{Prosen2010,Arkhipov2020}. We can therefore study the occurrence of Liouvillian EPs through the spectral properties of $M$. Since $M$ is tridiagonal with nonzero off-diagonal couplings, the eigenspace corresponding to each eigenvalue is one dimensional, making every spectral degeneracy of $M$ an EP.

Eliminating the pseudomode $c$ again gives a description of the memory, that we have used throughout this work. The mirror then feels the Laplace transform of the memory kernel, $\tilde K(\lambda)=\int_0^\infty K(\tau)e^{-\lambda\tau}d\tau$, evaluated at the eigenvalue $\lambda$ of the mode ( see Appendixes~\ref{app:bath} and~\ref{app:schur}). For the Lorentzian bath we write it as
\begin{equation}
\tilde K_{L}(\lambda)=\frac{\Gamma}{2}-\Sigma(\lambda),\qquad \Sigma(\lambda)=\frac{\Gamma}{2}\,\frac{\lambda}{\Lambda+\lambda},
\label{eq:Meff}
\end{equation}
where $\Gamma/2$ is the Markovian damping of the mirror and $\Sigma(\lambda)$ is the self-energy of the bath, which carries the whole effect of the memory. It vanishes for a broad bath ($\Lambda\to\infty$) and for a mode that does not decay ($\lambda\to0$). Its real part changes the damping of the mirror and its imaginary part shifts the frequency. The same function enters both parts of this work, at the complex eigenvalues of $M$ it moves and creates the EPs (Sec.~\ref{sec:EP}), and on the real frequency axis, $\lambda=-i\nu$, it fixes the mechanical response and the cooling (Sec.~\ref{sec:cooling}). For the super-Ohmic bath, the self-energy is already nonzero at the bare mechanical frequency, where it is imaginary and gives the frequency shift~\eqref{eq:shift}.

\section{Non-Markovian exceptional points}
\label{sec:EP}

\begin{figure*}[t]
\centering
\includegraphics[width=\textwidth]{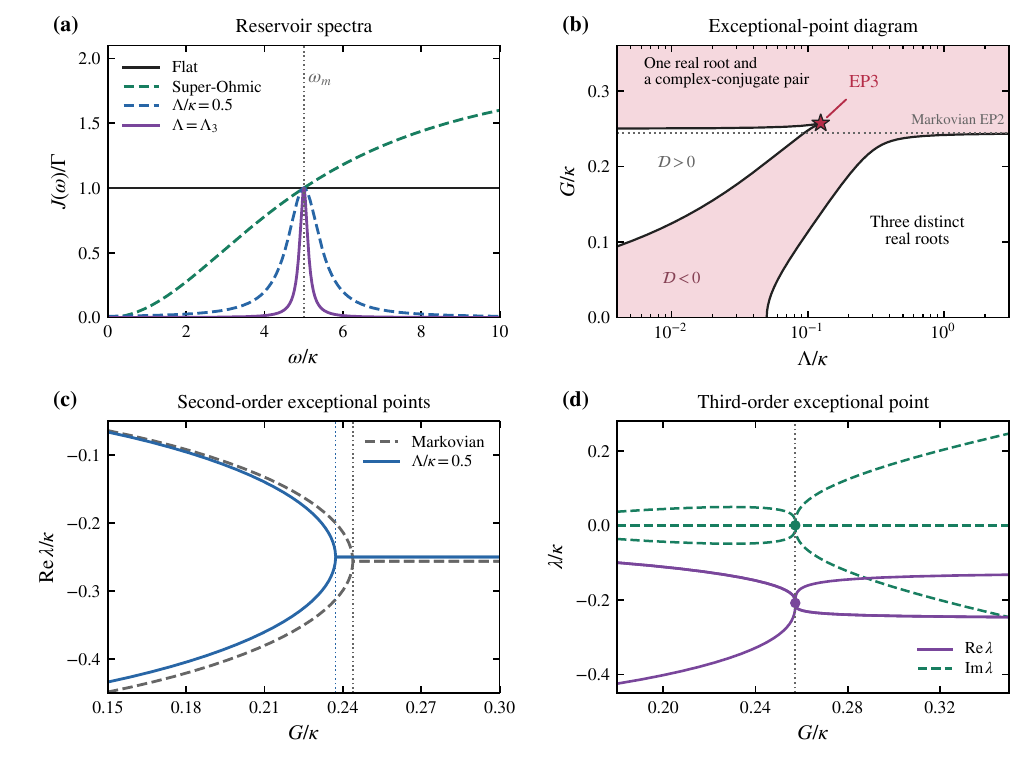}
\caption{Reservoir structure and exceptional points ($\Delta=-\omega_m$, parameters of Eq.~\eqref{eq:params}). (a) Spectral densities~\eqref{eq:Jflat}--\eqref{eq:JGB}, which all take the value $\Gamma$ at $\omega_m$ (dotted line): flat, super-Ohmic, and Lorentzian with $\Lambda=\kappa/2$ and $\Lambda=\Lambda_3$. (b) EP2 lines (solid) in the plane of bath width $\Lambda$ and coupling $G$. They separate the region where $M$ has three real eigenvalues from the shaded region where it has one real eigenvalue and a complex pair. Two EP2 lines meet at the EP3 (star), Eq.~\eqref{eq:EP3}. The lower line tends to the Markovian EP2 (dotted line) for $\Lambda\to\infty$ and ends at the mirror--bath EP, $\Lambda=2\Gamma$, for $G\to0$. (c) Real parts of the two merging eigenvalues versus $G$ for the flat (Markovian) bath (dashed) and for the Lorentzian bath with $\Lambda=\kappa/2$ (solid); the third eigenvalue of $M$ stays at $-\kappa/2$ and is not shown. Dotted lines: the two EP2s. (d) Real parts (solid) and imaginary parts (dashed) of the three eigenvalues of $M$ versus $G$ at $\Lambda=\Lambda_3$; all three merge at $G_3$ (dotted line).}
\label{fig:ep}
\end{figure*}

\subsection{Non-Markovian corrections to the second-order exceptional point}
\label{sec:EPleading}

To study the effects of reservoir memory on the EPs, we first
consider the case of a flat mechanical bath. In this case,
the pseudomode is absent and the system reduces to two coupled
modes with decay terms $\kappa/2$ and $\Gamma/2$, respectively.
On the red sideband ($\Delta=-\omega_m$), imposing the
coalescence condition on the two eigenvalues of the drift
matrix gives the well-known Markovian EP2~\cite{GB2026},
\begin{equation}
G_{\mathrm{EP2}}^{\mathrm{Mark}}=\frac{\kappa-\Gamma}{4},
\qquad
\lambda_{\mathrm{EP}}=-\frac{\kappa+\Gamma}{4}.
\label{eq:EPMark}
\end{equation}
Here, $G_{\mathrm{EP2}}^{\mathrm{Mark}}$ is the coupling at
which the EP2 occurs, while $\lambda_{\mathrm{EP}}$ is the
corresponding eigenvalue at which the eigenvectors coalesce. We use this result as a reference to study the corrections arising from the non-Markovian mechanical baths. Below this coupling, the two eigenmodes have different decay rates, whereas above this coupling, they decay at the same rate with different oscillation frequencies. The EP2 therefore marks the transition from overdamped to oscillatory dynamics of the optomechanical system in our work.

Figure~\ref{fig:ep}(a) shows the three spectral densities considered in this work at the same damping scale. Although the spectral densities take the same value at the mechanical frequency, their frequency dependence introduces different corrections to the dynamics of the system. To understand how these corrections affect the EP2, we consider the self-energy given in Eq.~\eqref{eq:Meff}. By eliminating the pseudomode, the mechanical term in the effective drift matrix becomes $-\Gamma/2+\Sigma(\lambda)$. The differences in the non-Markovian and the Markovian EP2 can be obtained by evaluating the self-energy at $\lambda=\lambda_{\mathrm{EP}}$, where the real part of $\Sigma$ gives the correction to the coupling and the imaginary part gives the correction to the detuning.

For the resonant Lorentzian bath, the self-energy evaluated at $\lambda_{\mathrm{EP}}$ is real. Therefore, there is no correction to the detuning at this order, and the EP2 coupling is obtained as
\begin{align}
G_{\mathrm{EP2}}
&\simeq \frac{\kappa-\Gamma}{4}
-\frac{\Gamma(\kappa+\Gamma)}
{4(4\Lambda-\kappa-\Gamma)}
\nonumber\\
&\simeq \frac{\kappa-\Gamma}{4}
-\frac{\Gamma(\kappa+\Gamma)}{16\Lambda},
\label{eq:EP2shift}
\end{align}
where the second expression is obtained in the limit $\Lambda\gg\kappa$. It can be seen from Eq.~\eqref{eq:EP2shift} that the reservoir memory lowers the EP2 coupling in this regime, while the detuning remains at $\Delta=-\omega_m$. Hence, the EP2 can be reached by tuning the optomechanical coupling $G$ alone. The above approximation is valid when the self-energy varies slowly around the Markovian EP eigenvalue and breaks down as $\Lambda$ approaches $(\kappa+\Gamma)/4$ (Appendix~\ref{app:schur}).

For the super-Ohmic mechanical bath, Ghosh and Bhattacharya~\cite{GB2026}
showed that the reservoir memory introduces corrections to both
the optomechanical coupling and the laser detuning. The
leading-order corrections obtained in their work are
\begin{align}
\delta\Delta_{\mathrm{EP}} &\simeq
\frac{\gamma\omega_m\Omega_c}
{2(\Omega_c^2+\omega_m^2)}, \\
\delta G_{\mathrm{EP}} &\simeq
\frac{\gamma\Omega_c^2}
{4(\Omega_c^2+\omega_m^2)},
\end{align}
with respect to the bare Markovian conditions
$\Delta=-\omega_m$ and $G=(\kappa-\gamma)/4$,
where $\gamma$ denotes the damping scale used in
Ref.~\cite{GB2026}.

However, in this work, we compare the reservoirs at the same
damping scale defined by $\Gamma=J(\omega_m)$. Under this
assumption, the self-energy correction for the super-Ohmic
bath, evaluated at the bare mechanical frequency, is imaginary
and is given by $\Sigma\simeq i\Gamma\Omega_c/(2\omega_m)$.
The correction to the detuning then takes the form
\begin{equation}
\delta\Delta_{\mathrm{EP}}
\simeq \frac{\Gamma\Omega_c}{2\omega_m}
=-\delta\omega_m,
\end{equation}
which corresponds to the shift in the mechanical frequency
given in Eq.~\eqref{eq:shift}. The EP2 coupling, to leading
order, remains at $(\kappa-\Gamma)/4$. Therefore, unlike
the Lorentzian bath, the laser detuning needs to be tuned
away from the bare red sideband to reach the EP2.

For the parameters considered in Eq.~\eqref{eq:params},
the Markovian EP2 occurs at
$G_{\mathrm{EP2}}^{\mathrm{Mark}}\simeq 0.244\,\kappa$.
For the Lorentzian bath with $\Lambda=\kappa/2$,
Eq.~\eqref{eq:EP2shift} gives
$G_{\mathrm{EP2}}\simeq 0.2372\,\kappa$, which is
approximately $3\%$ lower than the Markovian value. As we increase the width of the
bath to $\Lambda=5\kappa$, the EP2 coupling shifts to
$0.2434\,\kappa$, approaching the Markovian value.

Figure~\ref{fig:ep}(c) shows the real parts of the two
coalescing eigenvalues for the Markovian and Lorentzian
baths. It can be seen that for $\Lambda=\kappa/2$,
the eigenvalues coalesce at a lower coupling and at
$\lambda_{\mathrm{EP}}=-\kappa/4$, whereas for the
Markovian bath they coalesce at
$\lambda_{\mathrm{EP}}=-(\kappa+\Gamma)/4$. For comparison, if we consider the original damping
parameters of Ref.~\cite{GB2026}, where
$J(\omega_m)=\Gamma/2$, the EP2 occurs at approximately
$G_{\mathrm{EP2}}=0.2469\,\kappa$, with a leading-order
correction to the detuning of
$\delta\Delta_{\mathrm{EP}}\simeq\Gamma/4
\approx 0.006\,\kappa$.

\subsection{Emergence of a third-order exceptional point}
\label{sec:EPexact}

The introduction of the pseudomode increase the dimension of eigenspace by adding a third eigenvalue to the system, allowing for the possibility of a EP3. To obtain the exact conditions for the
EPs, we consider the characteristic polynomial of the
drift matrix $M$, which on the red sideband is given by
\begin{equation}
p(\lambda)=
\Big(\lambda+\frac{\kappa}{2}\Big)
\big[\lambda(\lambda+\Lambda)+\alpha^2\big]
+(\lambda+\Lambda)G^2.
\label{eq:charpoly}
\end{equation}

Figure~\ref{fig:ep}(b) shows the regions corresponding to
the different roots of the characteristic polynomial as a
function of the bath width $\Lambda$ and the optomechanical
coupling $G$. The double-root condition $p=p'=0$ locates
the EP2s, which can be calculated explicitly
(see Appendix~\ref{app:EP}). These EP2 lines separate the
parameter space corresponding to three distinct real
eigenvalues of $M$ from that with one real eigenvalue and
a complex-conjugate pair, effectively separating the
overdamped and oscillatory regimes.

For a broad bath, there is only one EP2 at a given bath
width. This branch tends to the Markovian EP2 as
$\Lambda\to\infty$ and terminates at $\Lambda=2\Gamma$
in the limit $G\to0$. The latter corresponds to the EP
of the mechanical mode and the pseudomode alone, which
is consistent with the condition obtained by Lin
\textit{et al.}~\cite{Lin2025}
(see Appendix~\ref{app:pseudomode}).
As the bath becomes narrower, two additional EP2 branches
appear. These branches meet at a common point where all
three eigenvalues of $M$ coalesce. This corresponds to
an EP3.

To obtain the conditions for the EP3, we impose
$p(\lambda_0)=p'(\lambda_0)=p''(\lambda_0)=0$.
By matching the coefficients of the characteristic
polynomial with those of $(\lambda-\lambda_0)^3$, we obtain
\begin{gather}
(\kappa-4\Lambda_3)^3
=54\,\Gamma\Lambda_3(\kappa-2\Lambda_3),
\nonumber\\
G_3^2=\frac{2(\kappa-\Lambda_3)^3}
{27(\kappa-2\Lambda_3)},\qquad
\lambda_0=-\frac{\kappa+2\Lambda_3}{6}.
\label{eq:EP3}
\end{gather}
Here, $\Lambda_3$ and $G_3$ give the conditions on the
bath width and the optomechanical coupling required to
reach the EP3, while $\lambda_0$ is the corresponding
coalesced eigenvalue.

For the parameters considered in Eq.~\eqref{eq:params},
we obtain a unique EP3 at $\Lambda_3\approx0.125\,\kappa$
and $G_3\approx0.257\,\kappa$, with the coalesced eigenvalue
$\lambda_0\approx-0.208\,\kappa$. It can be seen that the
EP3 occurs when the width of the mechanical bath is
approximately one-eighth of the cavity linewidth and
at a coupling nearly $6\%$ higher than the Markovian EP2.
In the limit $\kappa\to0$, Eq.~\eqref{eq:EP3} reduces to
the EP3 conditions obtained by Lin \textit{et al.}
for two lossless modes coupled to a Lorentzian
reservoir~\cite{Lin2025}.

Figure~\ref{fig:ep}(d) illustrates the coalescence of the
three eigenvalues at $G_3$. At the EP3, the time evolution
of the expectation values contains a term proportional
to $t^2e^{\lambda_0t}$, in contrast to the term
$te^{\lambda_{\mathrm{EP}}t}$ appearing at an EP2.
Furthermore, for a small fractional variation $\epsilon$
in the coupling, the eigenvalue splitting scales as
$|\epsilon|^{1/3}$ at the EP3, compared to
$|\epsilon|^{1/2}$ at an EP2~\cite{Kato1966,Heiss2012}.
The eigenvalues near the EP3 therefore exhibit a stronger
response to small perturbations in the coupling.

Since the trace of $M$ is $-(\kappa/2+\Lambda)$, which is
independent of $G$, the smallest of the three modal
decay rates cannot exceed $(\kappa/2+\Lambda)/3$.
This bound is reached at the EP3, where all three decay
rates become equal. Hence, the EP3 can be understood
as a three-mode generalization of critical damping. The physical origin of the EP3 in our model lies in the
memory of the mechanical bath. In the Markovian limit,
the mechanical bath only introduces a damping term in
the equations of motion, leaving two coupled dynamical
modes in the system. However, for a resonant Lorentzian
bath with a finite memory time, the pseudomode represents
an additional dynamical degree of freedom. The resulting
characteristic polynomial is therefore cubic rather than
quadratic, allowing for the coalescence of three
eigenvalues. It is important to note that the EP3 in
this system arises from the structure of the mechanical
reservoir, without the introduction of gain or an
additional optical mode. The occurrence of an EP3 also depends on the nature of the
coupling between the mechanical mode and the auxiliary mode.
For the Lorentzian bath, the coupling product is positive
($A_2=\alpha^2$), whereas for the super-Ohmic bath considered
in Ref.~\cite{GB2026}, it is negative ($A_2<0$).
For the parameters considered here, the triple-root condition
requires a positive coupling product in the latter model 
(Appendix~\ref{app:EP}).

\begin{figure*}[t]
\centering
\includegraphics[width=\textwidth]{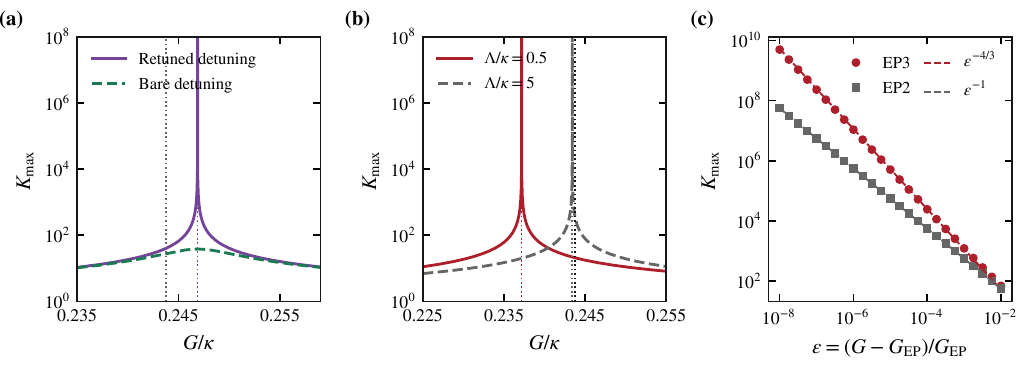}
\caption{Maximum Petermann factor near the EPs.
(a) Super-Ohmic bath with the damping strength considered
in Ref.~\cite{GB2026}, $J(\omega_m)=\Gamma/2$ and
$\Omega_c=\omega_m$, for the corrected detuning
$\Delta=\Delta_{\mathrm{EP}}$ (solid) and the bare
detuning $\Delta=-\omega_m$ (dashed).
(b) Lorentzian bath at $\Delta=-\omega_m$ for
$\Lambda=\kappa/2$ (solid) and $\Lambda=5\kappa$
(dashed). The dotted vertical lines in (a) and (b)
represent the corresponding EP2 couplings and the
Markovian EP2.
(c) Scaling of the Petermann factor with the relative
distance $\epsilon=(G-G_{\mathrm{EP}})/G_{\mathrm{EP}}$
from the EP, showing the $\epsilon^{-4/3}$ dependence
at the EP3 (circles) and the $\epsilon^{-1}$ dependence
at the EP2 (squares) for $\Lambda=\kappa/2$.}
\label{fig:petermann}
\end{figure*}

Hence, unlike the resonant Lorentzian
bath, the super-Ohmic bath does not exhibit an EP3 in the
parameter regime considered.

\subsection{Petermann factor and critical scaling}
\label{sec:petermann}

To further characterize the EPs obtained above, we
study the nonorthogonality of the eigenmodes of a non-Hermitian system using the Petermann factor ~\cite{Petermann1979,Wiersig2023}. For an eigenvalue
$\lambda_j$ of the drift matrix $M$, it is defined as
\begin{equation}
K_j=
\frac{\langle L_j|L_j\rangle\langle R_j|R_j\rangle}
{|\langle L_j|R_j\rangle|^2},
\label{eq:Pet}
\end{equation}
where $|R_j\rangle$ and $|L_j\rangle$ are the right
and left eigenvectors satisfying
$M|R_j\rangle=\lambda_j|R_j\rangle$ and
$M^\dagger|L_j\rangle=\lambda_j^*|L_j\rangle$,
respectively. For a normal matrix, the Petermann
factor is unity, whereas near an EP the overlap
$\langle L_j|R_j\rangle$ tends to zero, which leads
to the divergence of the Petermann factor.

For an EP of order $n$, the eigenvalue splitting
under a small perturbation $\epsilon$ is
proportional to $|\epsilon|^{1/n}$. The corresponding
dependence of the Petermann factor can be obtained
in terms of the separation between the eigenvalues
(Appendix~\ref{app:EP}), giving
\begin{equation}
K\propto|\epsilon|^{-2(n-1)/n}.
\label{eq:Petscaling}
\end{equation}
Hence, the Petermann factor diverges as
$|\epsilon|^{-1}$ at an EP2 and as
$|\epsilon|^{-4/3}$ at an EP3.
Figure~\ref{fig:petermann}(c) shows this dependence
for both EPs, where the slopes obtained numerically
are in agreement with Eq.~\eqref{eq:Petscaling}.
The difference in the slopes allows us to distinguish
between the two orders of EPs.

Figure~\ref{fig:petermann}(b) shows the variation of
the Petermann factor with the optomechanical coupling
$G$ for two different widths of the Lorentzian bath.
As discussed in Sec.~\ref{sec:EPleading}, the EP2
for this bath is reached by varying $G$ while keeping
the detuning fixed at $\Delta=-\omega_m$.
However, if the coupling is kept at the Markovian
value $G=(\kappa-\Gamma)/4$, the Petermann factor
equals some finite value. For a wide broad Lorentzian bath, its
value can be given roughly as
(Appendix~\ref{app:EP})
\begin{equation}
K_{\mathrm{Lor}}\simeq
\frac{2\Lambda(\kappa-\Gamma)}
{\Gamma(\kappa+\Gamma)},
\qquad \Lambda\gg\kappa.
\label{eq:KLorMark}
\end{equation}
This shows that the Petermann factor increases linearly with the bath width $\Lambda$, as the EP2 approaches its
Markovian side.

For the super-Ohmic bath, the divergence of the
Petermann factor is recovered only when the laser
detuning is also corrected~\cite{GB2026}. As seen
in Fig.~\ref{fig:petermann}(a), the Petermann factor
remains finite at the red sideband for bare detuning and reaches maximum around the order of $10^2$. This shows that with the Markovian detuning we might get close to an EP without exactly reaching it. Whereas for the resonant
Lorentzian bath a correction term to the optomechanical
coupling is enough, for the super-Ohmic bath
a correction to the laser detuning is needed.
Thus, the spectral properties of the mechanical
bath play an important role in determining the
experimental conditions required to reach an EP.

\begin{figure*}[t]
\centering
\includegraphics[width=\textwidth]{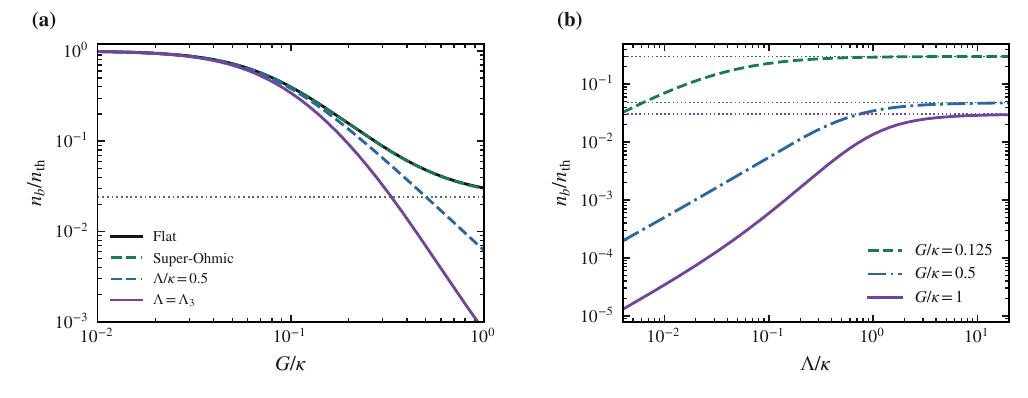}
\caption{Steady-state cooling ratio $n_b/\nth$ in the RWA for baths at equal damping scale (parameters of Eq.~\eqref{eq:params}; super-Ohmic bath of Eq.~\eqref{eq:JGB} with the laser retuned). (a) Versus $G$: the flat and super-Ohmic baths approach the floor $\Gamma/(\kappa+\Gamma)$ (dotted line), while the Lorentzian bath keeps cooling, faster for a narrower bath. (b) Lorentzian bath versus the width $\Lambda$ at fixed $G$: a narrower bath cools better, and the Markovian values (dotted lines) return for $\Lambda\to\infty$.}
\label{fig:cooling}
\end{figure*}

\section{Steady state and mechanical cooling}
\label{sec:cooling}

Till now we have studied how the system evolves in time and its spectral properties. We now want to know more about the statistical properties, like how many phonons remain in the mirror in the steady state. Without the laser, the mirror reaches the thermal phonon number $\nth$. Sideband cooling uses the red detuned laser to make the steady-state phonon number $n_b=\langle b^\dagger b\rangle$ much smaller than $\nth$~\cite{WilsonRae2007,Marquardt2007,Teufel2011,Chan2011}.


\subsection{Markovian cooling limit}
\label{sec:ness}

The mirror is coupled to a hot mechanical reservoir
with thermal occupation $\nth$ irrespective of the
laser drive. When the laser is switched on, it is
also coupled through the cavity to a cold optical
(vacuum) reservoir with occupation zero.
Thus, the steady state is not a thermal equilibrium
state, and there is a steady flow of heat from the hot
mechanical reservoir, through the mirror and the
cavity, into the cold optical reservoir
[Fig.~\ref{fig:setup}(b)]. As the model is linear
and we assume the noise as Gaussian, so is the steady state.
It can be obtained by solving the Lyapunov equation
for the second moments (Appendix~\ref{app:cooling}).
Within the RWA, the reduced state of the mirror
is thermal and is characterized by its mean phonon
number $n_b$.

For the case of a flat mechanical bath, the mean
phonon number of the mirror in the steady state
is obtained as
\begin{gather}
n_b=\frac{\Gamma\,\nth+
\Gamma_{\mathrm{cool}}\cdot0}
{\Gamma+\Gamma_{\mathrm{cool}}},\nonumber\\
\Gamma_{\mathrm{cool}}=
\frac{\kappa\,\Omega}{\kappa+\Omega},
\qquad
\Omega=\frac{4G^2}{\kappa+\Gamma}.
\label{eq:coolMark}
\end{gather}
It can be seen from Eq.~\eqref{eq:coolMark} that
the phonon number is a weighted average of the
occupations of the two reservoirs, depending on
their respective rates $\Gamma$ and
$\Gamma_{\mathrm{cool}}$~\cite{Zhao2024}. We took $\Omega$ to describe the effective rate of
excitation transfer between the mirror and the
cavity, whereas $\kappa$ is the rate at which
photons escapes from cavity. The effective
cooling rate is therefore determined by both
these processes given as
$1/\Gamma_{\mathrm{cool}}=1/\Omega+1/\kappa$.

As we increase the coupling $G$,
the rate $\Omega$ of transfer increases, and in the strong
coupling limit $\Gamma_{\mathrm{cool}}\to\kappa$.
The normalised phonon number then saturates to
the Markovian cooling limit such that
\begin{equation}
\frac{n_b}{\nth}\to\frac{\Gamma}{\kappa+\Gamma}
\qquad(G\to\infty).
\label{eq:floor}
\end{equation}
We interpret it by understanding that even though increasing $G$ allows for a faster exchange of
excitations between the mirror and the cavity,
the rate at which these excitations leave the
system is still limited by the optical decay
rate $\kappa$. Therefore, in this model, further
increasing the coupling does not improve the
cooling beyond this limit. For the parameters
considered in Eq.~\eqref{eq:params}, we have obtained
$n_b/\nth\simeq0.024$ in the strong coupling limit.

\subsection{Cooling with a resonant mechanical reservoir}
\label{sec:coolLor}

For the case of a Lorentzian mechanical bath, we have
obtained the steady state of the three-mode system
by solving the Lyapunov equation for the second
moments (Appendix~\ref{app:cooling}). The normalized
phonon number of the mirror is given by
\begin{equation}
\frac{n_b}{\nth}=
\frac{\Gamma\Lambda\,
(8G^2\Lambda+2\Gamma\Lambda\kappa+2\Lambda\kappa^2+\kappa^3)}
{(4G^2+\Gamma\kappa)
(2G^2\kappa+2\Gamma\Lambda^2+2\Lambda^2\kappa+\Lambda\kappa^2)}.
\label{eq:coolLor}
\end{equation}
It can be seen from Eq.~\eqref{eq:coolLor} that in
the absence of the optomechanical coupling ($G=0$),
the mirror remains in thermal equilibrium with the
mechanical bath, with $n_b=\nth$. In the limit of a
broad bath ($\Lambda\to\infty$), we recover the
Markovian result given in Eq.~\eqref{eq:coolMark}.
However, in the strong coupling limit, we have
obtained
\begin{equation}
\frac{n_b}{\nth}\sim\frac{\Gamma\Lambda^2}{\kappa G^2}
\qquad(G\to\infty).
\label{eq:coolasym}
\end{equation}
Thus, unlike the Markovian bath, the resonant
Lorentzian bath does not show a finite cooling
floor within the RWA model. For the super-Ohmic
bath, the phonon number has been calculated
numerically using the mechanical response function
(Appendix~\ref{app:cooling}), with the laser detuning
corrected for the shift in the mechanical frequency.

Figure~\ref{fig:cooling}(a) shows the variation of
the normalized phonon number with the optomechanical
coupling $G$ for the three mechanical baths.
In the weak coupling regime, the cooling obtained
for the three baths is similar. However, as we
increase the coupling, the flat and super-Ohmic
baths approach the Markovian cooling limit
$\Gamma/(\kappa+\Gamma)\approx0.024$ over the
range considered, whereas for the Lorentzian bath
the phonon number continues to decrease.
For $G=0.5\,\kappa$, we have obtained
$n_b/\nth\approx0.048$ for the flat bath,
$0.024$ for the Lorentzian bath with
$\Lambda=\kappa/2$, and $0.007$ for
$\Lambda=\Lambda_3$.

Furthermore, Fig.~\ref{fig:cooling}(b) shows
the dependence of the phonon number on the bath
width $\Lambda$ for different values of $G$.
It can be observed that for a given coupling,
the cooling improves as the width of the
Lorentzian bath decreases. On increasing the
bath width, the phonon number approaches its
corresponding Markovian value.

This improvement in cooling can be understood
from the frequency dependence of the mechanical
bath. In the strong coupling regime, the cavity
and mechanical modes hybridize, resulting in two
normal modes at approximately $\nu=\pm G$ in the
rotating frame~\cite{Dobrindt2008,Groeblacher2009}.
The spectral density of the Lorentzian bath at
these frequencies is given by
\begin{equation}
J(\omega_m\pm G)=
\frac{\Gamma\Lambda^2}{G^2+\Lambda^2}.
\end{equation}
For a narrow Lorentzian bath, increasing $G$
moves the hybridized modes away from the peak
of the spectral density, thereby reducing their
thermal excitation from the mechanical bath.
However, for a flat bath, the spectral density
remains constant at these frequencies.
The improvement in cooling is therefore due to
the reduced transfer of thermal excitations from
the mechanical bath, rather than an increase in
the optical decay rate $\kappa$.

It should also be noted that although the
occurrence of an EP3 and the improvement in
cooling are both associated with the narrow
Lorentzian bath, the EP3 does not correspond
to the optimal cooling condition. At the EP3,
we have obtained $n_b/\nth\approx0.05$, whereas
for the same bath at $G=0.5\,\kappa$, the phonon
number reduces to approximately $0.007$.

The cooling behaviour obtained in
Eq.~\eqref{eq:coolasym} is an asymptotic result
within the RWA and requires
$\kappa,\Lambda\ll G\ll\omega_m$.
For the parameters considered in this work,
$\omega_m=5\kappa$, this regime is limited.
Hence, the $G^{-2}$ dependence cannot be
extended to arbitrarily large couplings.
The counter-rotating terms and the resulting
quantum backaction, which have not been considered
in this work, introduce further limitations to
sideband cooling~\cite{WilsonRae2007,Marquardt2007}.
Furthermore, any additional Markovian damping
of the mechanical mode would introduce a finite
cooling floor.

\section{Conclusions}
\label{sec:conclusion}

We have analysed the spectral and steady-state properties
of a red-detuned optomechanical system coupled to a
resonant Lorentzian mechanical reservoir and compared
these with those obtained for a flat and a super-Ohmic
reservoir. Using the method of pseudomode embedding,
we have described the system through a three-mode model
governed by a time-independent master equation.
Eliminating the pseudomode then allows us to obtain the
frequency-dependent self-energy of the mechanical
reservoir, which appears in both the eigenvalue problem
and the mechanical response of the system.

Analytical expressions have been derived for the
locations of the EP2s. The presence of reservoir
memory reduces the optomechanical coupling strength
required to reach the cavity--mechanical EP2,
whilst maintaining the detuning at its Markovian
value. Consequently, the EP2 can be reached by varying
the optomechanical coupling $G$ alone. Moreover, at the
point where the two EP2 branches meet, we have identified
an EP3 without the introduction of gain. For the chosen
parameters, this occurs at $\Lambda_3\approx0.125\,\kappa$
and $G_3\approx0.257\,\kappa$. The EPs have been further
characterised using the Petermann factor, which exhibits
the expected scaling behaviour near both the EP2 and EP3.
However, for the super-Ohmic reservoir, the detuning must
be adjusted to reach the EP2, and no EP3 has been
identified in the parameter regime considered.

We have also derived an analytical expression for the
mechanical phonon occupation in the steady
state. On comparing the reservoirs at the same
damping scale, the super-Ohmic and flat reservoirs
exhibit similar cooling behaviour over the parameter
range considered. However, for the resonant Lorentzian
reservoir, we have obtained a $G^{-2}$ dependence of
the normalised phonon occupation in the strong coupling
limit, given by $\Gamma\Lambda^2/(\kappa G^2)$.
This has been related to the spectral density of the
mechanical reservoir at the frequencies of the
hybridised optomechanical modes. As the mode frequencies
move away from the peak of the spectral density, their
thermal excitation is reduced, allowing for cooling
beyond the Markovian limit. Whilst both the EP3 and
the enhanced cooling arise from the spectral structure
of the mechanical reservoir, the EP3 does not correspond
to the optimal cooling condition.

The spectral and steady-state analyses presented here
have been carried out within the rotating-wave
approximation (RWA). Consequently, the asymptotic
cooling behaviour cannot be extended to arbitrarily
large values of the optomechanical coupling.
Our analysis also assumes a single resonant Lorentzian
reservoir with an approximately constant thermal
occupation over the relevant frequency range.
The effects of counter-rotating terms and the frequency
dependence of the thermal occupation, particularly at
low temperatures, have not been considered in this work.
Moreover, additional Markovian mechanical damping
would introduce a finite cooling floor.

Further work could involve the physical realisation of
the resonant mechanical reservoir by coupling the mirror
to an additional lossy mechanical mode. It would also
be of interest to consider reservoirs with multiple
spectral peaks and study their effects on the occurrence
of higher-order EPs and the steady state. Overall, this work has examined the role of the spectral
structure of a non-Markovian reservoir in determining
the spectral degeneracies and statistical properties of
an open quantum system. The reservoir self-energy
provides a common framework for understanding these
effects in the optomechanical system considered here.


\appendix

\section{Non-Markovian mechanical damping}
\label{app:bath}

\paragraph*{Rotating frame.}
Near the red sideband, $\Delta\simeq-\omega_m$, we move
to a frame rotating at the mechanical frequency using
the transformation
\begin{equation}
    U(t)=\exp\!\big[i\omega_m t
    (a^\dagger a+b^\dagger b)\big].
    \label{eq:Urot}
\end{equation}
Under this transformation, we have
\begin{equation}
    a\to ae^{-i\omega_m t},\qquad
    b\to be^{-i\omega_m t}.
\end{equation}
The free Hamiltonian reduces to
$-(\Delta+\omega_m)a^\dagger a$, while the
two-mode-squeezing terms transform as
\begin{equation}
    ab\to ab\,e^{-2i\omega_m t},\qquad
    a^\dagger b^\dagger\to
    a^\dagger b^\dagger e^{2i\omega_m t}.
    \label{eq:rotcoupling}
\end{equation}
For $\omega_m\gg\kappa,G,\Gamma$, these terms are
neglected under the RWA, giving Eq.~\eqref{eq:H}.

\paragraph*{System--bath Hamiltonian.}
We consider the mechanical bath to be a collection
of harmonic oscillators coupled to the mechanical
mode through the Hamiltonian~\cite{Breuer2002,Gardiner2004}
\begin{align}
    H_{mb}={}&\omega_m b^\dagger b
    +\sum_k\omega_k d_k^\dagger d_k \nonumber\\
    &+\sum_k\left(g_k b^\dagger d_k
    +g_k^*bd_k^\dagger\right),
    \label{eq:A1}
\end{align}
where $g_k$ denotes the system--bath coupling.
Solving the Heisenberg equation for the bath modes,
we obtain
\begin{equation}
    d_k(t)=d_k(0)e^{-i\omega_kt}
    -ig_k^*\int_0^t
    e^{-i\omega_k(t-s)}b(s)\,ds.
    \label{eq:A2}
\end{equation}
Substituting this into the equation of motion of
the mechanical mode gives
\begin{align}
    \dot b={}&-i\omega_mb-iGa+F_{\mathrm{lab}}(t)
    \nonumber\\
    &-\int_0^t\sum_k|g_k|^2
    e^{-i\omega_k(t-s)}b(s)\,ds,
    \label{eq:A3}
\end{align}
where
\begin{equation}
    F_{\mathrm{lab}}(t)
    =-i\sum_k g_kd_k(0)e^{-i\omega_kt}.
\end{equation}

In the continuum limit, the spectral density is
defined as
\begin{equation}
    J(\omega)=2\pi\sum_k|g_k|^2
    \delta(\omega-\omega_k).
    \label{eq:Jdef}
\end{equation}
Moving to the rotating frame, with
$\nu=\omega-\omega_m$ and
$F(t)=F_{\mathrm{lab}}(t)e^{i\omega_mt}$,
we obtain the memory kernel
\begin{equation}
    K(\tau)=\int_{-\omega_m}^{\infty}
    \frac{d\nu}{2\pi}\,
    J(\omega_m+\nu)e^{-i\nu\tau}.
\end{equation}
For the Lorentzian bath with $\Lambda\ll\omega_m$,
the lower limit can be extended to $-\infty$,
giving Eq.~\eqref{eq:K}.

\paragraph*{Noise correlations.}
Assuming that the bath is initially in a thermal
state, we have
\begin{equation}
    \langle d_k^\dagger(0)d_{k'}(0)\rangle
    =n(\omega_k)\delta_{kk'},
\end{equation}
where $n(\omega)$ is the Bose--Einstein occupation.
Writing $J_\nu=J(\omega_m+\nu)$ and
$n_\nu=n(\omega_m+\nu)$, we obtain
\begin{align}
    \langle F^\dagger(t)F(t')\rangle
    &=
    \int\frac{d\nu}{2\pi}\,
    J_\nu n_\nu e^{i\nu(t-t')},
    \nonumber\\
    \langle F(t)F^\dagger(t')\rangle
    &=
    \int\frac{d\nu}{2\pi}\,
    J_\nu(n_\nu+1)e^{-i\nu(t-t')}.
    \label{eq:A4}
\end{align}
For $n_\nu\simeq\nth$, these reduce to
\begin{align}
    \langle F^\dagger(t)F(t')\rangle
    &=\nth K(t'-t),\nonumber\\
    \langle F(t)F^\dagger(t')\rangle
    &=(\nth+1)K(t-t').
\end{align}

\paragraph*{Memory kernels.}
For the flat bath, $K(\tau)=\Gamma\delta(\tau)$,
giving the Markovian damping term $-(\Gamma/2)b$.
For the Lorentzian bath, evaluating
Eq.~\eqref{eq:K} by residues gives
\begin{align}
    K_L(\tau)
    &=
    \int\frac{d\nu}{2\pi}
    \frac{\Gamma\Lambda^2}{\nu^2+\Lambda^2}
    e^{-i\nu\tau}\nonumber\\
    &=\frac{\Gamma\Lambda}{2}e^{-\Lambda|\tau|}.
    \label{eq:A5}
\end{align}
The corresponding Laplace transform is
\begin{gather}
    \tilde K(s)=\int_0^\infty
    K(\tau)e^{-s\tau}\,d\tau,\nonumber\\
    \tilde K_L(s)=\frac{\Gamma\Lambda}{2(\Lambda+s)}.
    \label{eq:A6}
\end{gather}
In the limit $\Lambda\to\infty$,
$\tilde K_L(s)\to\Gamma/2$, recovering the
Markovian damping.

For the super-Ohmic spectral density in
Eq.~\eqref{eq:JGB}, we consider the effective
two-sided kernel of Ref.~\cite{GB2026}.
In the laboratory frame, its Laplace transform
evaluated at $s=-i\omega_m$ is given by
\begin{equation}
    \tilde K_{\mathrm{SO}}(-i\omega_m)
    =\frac{\Gamma}{2}
    -i\frac{\Gamma\Omega_c}{2\omega_m}.
    \label{eq:A7}
\end{equation}
The real part gives the damping
$J(\omega_m)/2=\Gamma/2$, while the imaginary
part gives the frequency shift in
Eq.~\eqref{eq:shift}.

\section{Pseudomode mapping}
\label{app:pseudomode}

Using the Lorentzian kernel in Eq.~\eqref{eq:KLor},
the equation of motion of the mechanical mode
takes the form
\begin{equation}
    \dot b=-iGa
    -\frac{\Gamma\Lambda}{2}
    \int_0^t e^{-\Lambda(t-s)}b(s)\,ds+F(t).
    \label{eq:B1}
\end{equation}
We introduce a pseudomode $c$ at the mechanical
frequency, with the equations of motion
\begin{align}
    \dot b&=-iGa-i\alpha c,\nonumber\\
    \dot c&=-i\alpha b-\Lambda c
    +\sqrt{2\Lambda}\,\xi(t),
    \label{eq:B2}
\end{align}
where $\xi(t)$ is the Markovian noise introduced
in Sec.~\ref{sec:model}.

Solving the equation for $c(t)$, we obtain
\begin{align}
    c(t)={}&-i\alpha\int_0^t
    e^{-\Lambda(t-s)}b(s)\,ds
    +c_{\mathrm{free}}(t),\nonumber\\
    c_{\mathrm{free}}(t)={}&c(0)e^{-\Lambda t}
    +\sqrt{2\Lambda}\int_0^t
    e^{-\Lambda(t-s)}\xi(s)\,ds.
    \label{eq:B3}
\end{align}
Substituting this into the equation for $b(t)$ gives
\begin{equation}
    \dot b=-iGa
    -\alpha^2\int_0^t
    e^{-\Lambda(t-s)}b(s)\,ds
    -i\alpha c_{\mathrm{free}}(t).
    \label{eq:B4}
\end{equation}
Comparing Eqs.~\eqref{eq:B1} and~\eqref{eq:B4},
we obtain
\begin{equation}
    \alpha^2=\frac{\Gamma\Lambda}{2},
    \qquad
    F_{\mathrm{eff}}(t)=-i\alpha c_{\mathrm{free}}(t).
\end{equation}

Taking $c(0)$ to be in a thermal state with
occupation $\nth$, the effective noise correlation
is given by
\begin{align}
    \langle F_{\mathrm{eff}}^\dagger(t)
    F_{\mathrm{eff}}(t')\rangle
    &=\alpha^2\nth e^{-\Lambda|t-t'|}
    \nonumber\\
    &=\nth K_L(t-t').
    \label{eq:B5}
\end{align}
The anti-normally ordered correlation is obtained
by replacing $\nth$ with $\nth+1$. Thus, both
the memory kernel and the noise correlations are
reproduced~\cite{Tamascelli2018,Lin2025}.

The corresponding master equation is
\begin{align}
    \dot\rho={}&-i[H',\rho]
    +\kappa\mathcal{D}[a]\rho\nonumber\\
    &+2\Lambda(\nth+1)\mathcal{D}[c]\rho
    +2\Lambda\nth\mathcal{D}[c^\dagger]\rho,
    \label{eq:ME}
\end{align}
with
\begin{align}
    H'={}&-(\Delta+\omega_m)a^\dagger a
    +G(a^\dagger b+ab^\dagger)\nonumber\\
    &+\alpha(b^\dagger c+bc^\dagger),
    \label{eq:Hprime3}
\end{align}
and the dissipator
\begin{equation}
    \mathcal{D}[L]\rho
    =L\rho L^\dagger
    -\frac12\{L^\dagger L,\rho\}.
\end{equation}

\paragraph*{Limiting cases.}
For $\Lambda\to\infty$, adiabatically eliminating
the pseudomode gives the deterministic contribution
\begin{equation}
    c\simeq-\frac{i\alpha}{\Lambda}b,
    \qquad
    -i\alpha c\simeq-\frac{\Gamma}{2}b,
\end{equation}
which is the Markovian damping term.

For $G=0$, the eigenvalues of the mechanical
mode--pseudomode subsystem are given by
\begin{equation}
    \lambda=-\frac{\Lambda}{2}
    \pm\sqrt{\frac{\Lambda^2}{4}-\alpha^2}.
    \label{eq:B6}
\end{equation}
The eigenvalues coalesce at $\Lambda=2\Gamma$,
in agreement with Ref.~\cite{Lin2025}.
This corresponds to the end point of the EP2
branch in Fig.~\ref{fig:ep}(b).

\paragraph*{Note.}
The mapping is exact within the mechanical
system--bath RWA, the extension of the Lorentzian
to all $\nu$, and the approximation
$n(\omega)\simeq\nth$. For a frequency-dependent
thermal occupation, additional pseudomodes may
be required~\cite{Tamascelli2019}.

\section{Schur-complement reduction and self-energy}
\label{app:schur}

Writing the characteristic matrix in block form,
\begin{equation}
    \lambda I-M=
    \begin{pmatrix}
        A(\lambda)&B\\
        C&D(\lambda)
    \end{pmatrix},
\end{equation}
where
\begin{gather}
    A(\lambda)=
    \begin{pmatrix}
        \lambda-i(\Delta+\omega_m)+\kappa/2&iG\\
        iG&\lambda
    \end{pmatrix},\nonumber\\
    B=\begin{pmatrix}0\\i\alpha\end{pmatrix},
    \qquad
    C=\begin{pmatrix}0&i\alpha\end{pmatrix},
    \qquad D(\lambda)=\lambda+\Lambda,
\end{gather}
the Schur-complement identity for
$\lambda\neq-\Lambda$ gives
\begin{align}
    \det(\lambda I-M)
    &=(\lambda+\Lambda)
    \det\left[A-BD^{-1}C\right]\nonumber\\
    &=(\lambda+\Lambda)
    \det[\lambda I-M_{\mathrm{eff}}(\lambda)].
    \label{eq:C1}
\end{align}
We thus obtain the effective two-mode matrix
\begin{equation}
    M_{\mathrm{eff}}(\lambda)=
    \begin{pmatrix}
        i(\Delta+\omega_m)-\kappa/2&-iG\\
        -iG&-\dfrac{\alpha^2}{\lambda+\Lambda}
    \end{pmatrix}.
    \label{eq:C2}
\end{equation}
The mechanical term can be expressed as
\begin{equation}
    -\frac{\alpha^2}{\lambda+\Lambda}
    =-\frac{\Gamma}{2}+\Sigma(\lambda),
    \qquad
    \Sigma(\lambda)=
    \frac{\Gamma\lambda}{2(\lambda+\Lambda)}.
\end{equation}

\paragraph*{Leading-order EP2 corrections.}
Evaluating the self-energy at the Markovian EP
eigenvalue $\lambda_0=-(\kappa+\Gamma)/4$,
the leading-order corrections are given
by~\cite{GB2026}
\begin{equation}
    \delta\Delta_{\mathrm{EP}}
    \simeq\mathrm{Im}\,\Sigma_0,\qquad
    \delta G_{\mathrm{EP}}
    \simeq\frac12\mathrm{Re}\,\Sigma_0,
    \label{eq:GBrule}
\end{equation}
where $\Sigma_0=\Sigma(\lambda_0)$.
For the Lorentzian bath,
\begin{equation}
    \Sigma_0=
    -\frac{\Gamma(\kappa+\Gamma)}
    {2(4\Lambda-\kappa-\Gamma)},
\end{equation}
which gives Eq.~\eqref{eq:EP2shift}.
The approximation requires a weak and slowly varying
self-energy near $\lambda_0$, with
\begin{equation}
    |\Sigma'(\lambda_0)|
    =\frac{\Gamma\Lambda}
    {2(\Lambda+\lambda_0)^2}\ll1.
    \label{eq:validity}
\end{equation}
This condition breaks down as
$\Lambda\to(\kappa+\Gamma)/4$.

For the super-Ohmic bath, using Eq.~\eqref{eq:A7},
we obtain the leading-order self-energy relative to
the equal-damping Markovian reference as
\begin{align}
    \Sigma_0
    &\simeq\frac{\Gamma}{2}
    -\tilde K_{\mathrm{SO}}(-i\omega_m)\nonumber\\
    &=i\frac{\Gamma\Omega_c}{2\omega_m}.
\end{align}
Hence, to leading order,
\begin{equation}
    \delta\Delta_{\mathrm{EP}}
    \simeq\frac{\Gamma\Omega_c}{2\omega_m},
    \qquad
    \delta G_{\mathrm{EP}}\simeq0.
\end{equation}
For the parameters considered, the exact EP2
coupling differs from $(\kappa-\Gamma)/4$
by less than $10^{-5}\kappa$.

\paragraph*{Note.}
The reduced characteristic equation can also
be written as
\begin{align}
    \mathcal{F}(\lambda)={}&
    \left[\lambda-i(\Delta+\omega_m)
    +\frac{\kappa}{2}\right]\nonumber\\
    &\times\left[\lambda+\frac{\Gamma}{2}
    -\Sigma(\lambda)\right]+G^2=0.
\end{align}
The same expression evaluated at $\lambda=-i\nu$
determines the denominator of the mechanical
response in Appendix~\ref{app:cooling}. Thus,
the self-energy enters both the spectral problem
and the steady-state calculation.

\section{Exceptional points and Petermann factor}
\label{app:EP}

\paragraph*{Characteristic polynomial.}
Keeping the detuning free, the characteristic
polynomial of $M$ is given by
\begin{gather}
    p(\lambda)=Xh(\lambda)+g(\lambda)G^2,\nonumber\\
    X=\lambda-i(\Delta+\omega_m)+\frac{\kappa}{2},
    \nonumber\\
    g(\lambda)=\lambda+\Lambda,\qquad
    h(\lambda)=\lambda g(\lambda)+\alpha^2.
    \label{eq:D0}
\end{gather}
On the red sideband, we have
$p(\lambda)=\lambda^3+c_2\lambda^2+c_1\lambda+c_0$,
with
\begin{align}
    c_2&=\Lambda+\frac{\kappa}{2},\nonumber\\
    c_1&=G^2+\frac{\Gamma\Lambda}{2}
    +\frac{\kappa\Lambda}{2},\nonumber\\
    c_0&=G^2\Lambda+\frac{\Gamma\Lambda\kappa}{4}.
    \label{eq:D1}
\end{align}
For nonzero $G$ and $\alpha$, the minor of
$\lambda I-M$ obtained by removing the first
row and last column is $-G\alpha\neq0$.
Hence, each eigenspace is one-dimensional.

\paragraph*{EP2 conditions.}
The double-root conditions $p=p'=0$ give
\begin{align}
    Xh+gG^2&=0,\nonumber\\
    h+Xh'+G^2&=0.
\end{align}
Solving for $G^2$ and $X$, we obtain
\begin{equation}
    G^2=\frac{h^2}{g^2-\alpha^2},
    \qquad
    X=-\frac{gh}{g^2-\alpha^2}.
    \label{eq:D3}
\end{equation}
On the red sideband, $X=\lambda+\kappa/2$,
giving
\begin{equation}
    \left(\lambda+\frac{\kappa}{2}\right)
    (g^2-\alpha^2)+gh=0.
    \label{eq:D4}
\end{equation}
Substituting $\alpha^2=\Gamma\Lambda/2$,
we have obtained the EP2 branches in
Fig.~\ref{fig:ep}(b) by solving the resulting
quadratic equation in $\Lambda$ for $\lambda<0$,
with $\Lambda>0$ and $G^2>0$.
An EP2 additionally requires $p''\neq0$.

\paragraph*{EP3 conditions.}
Imposing $p=p'=p''=0$ and matching the
coefficients of $p(\lambda)$ with those of
$(\lambda-\lambda_0)^3$, we obtain
\begin{equation}
    \lambda_0=-\frac{c_2}{3},\qquad
    c_1=\frac{c_2^2}{3},\qquad
    c_0=\frac{c_2^3}{27}.
    \label{eq:D6}
\end{equation}
Substituting the coefficients from
Eq.~\eqref{eq:D1} gives Eq.~\eqref{eq:EP3}.
For $\Gamma=\kappa/40$, the resulting cubic
has a single real root at $\Lambda_3=0.1246\,\kappa$.

In the limit $\kappa\to0$, we recover the
conditions of Ref.~\cite{Lin2025},
\begin{equation}
    \Gamma=\frac{16\Lambda_3}{27},
    \qquad G_3=\frac{\Lambda_3}{3\sqrt{3}}.
\end{equation}
For $\Gamma\to0$, we obtain
$\Lambda_3=G_3=\kappa/4$.
At $\Gamma=0$, however, the pseudomode is
decoupled and the degeneracy is no longer an EP3.

Writing $M=\lambda_0 I+N$ at the EP3, with
$N^3=0$ and $N^2\neq0$, the expectation values
evolve as
\begin{equation}
    v(t)=e^{\lambda_0t}
    \left(I+Nt+\frac{N^2t^2}{2}\right)v(0).
    \label{eq:dynEP3}
\end{equation}

\paragraph*{General three-mode chain.}
For a tridiagonal drift matrix with diagonal
elements $-d_i$, the characteristic polynomial
can be written as
\begin{align}
    p(\lambda)={}&
    (\lambda+d_1)(\lambda+d_2)(\lambda+d_3)
    \nonumber\\
    &+A_1(\lambda+d_3)+A_2(\lambda+d_1),
    \label{eq:chainpoly}
\end{align}
where
\begin{equation}
    A_1=-m_{12}m_{21},\qquad
    A_2=-m_{23}m_{32}.
\end{equation}
Matching the coefficients with those of
$(\lambda-\lambda_0)^3$, where
$\lambda_0=-(d_1+d_2+d_3)/3$, we obtain
for $d_1\neq d_3$
\begin{equation}
    A_1=\frac{V^3}{27S},
    \qquad A_2=\frac{U^3}{27S},
    \label{eq:D10}
\end{equation}
with
\begin{gather}
    U=p_d+2q_d,\qquad V=2p_d+q_d,\nonumber\\
    S=p_d+q_d,\qquad
    p_d=d_1-d_2,\qquad q_d=d_2-d_3.
\end{gather}
For the Lorentzian bath, substituting
\begin{gather}
    d_1=\frac{\kappa}{2},\qquad
    d_2=0,\qquad d_3=\Lambda,\nonumber\\
    A_1=G^2,\qquad A_2=\frac{\Gamma\Lambda}{2}
\end{gather}
gives the EP3 conditions in Eq.~\eqref{eq:EP3}.

\paragraph*{Petermann factor.}
We consider a small relative variation in the
optomechanical coupling,
\begin{equation}
    \epsilon=\frac{G-G_{\mathrm{EP}}}{G_{\mathrm{EP}}}.
\end{equation}
For a simple eigenvalue $\lambda_j$, the adjugate
of $\lambda_j I-M$ is proportional to
$|R_j\rangle\langle L_j|$, with
\begin{equation}
    \mathrm{tr}\left[
    \mathrm{adj}(\lambda_j I-M)\right]
    =p'(\lambda_j).
\end{equation}
Hence, the Petermann factor can be expressed as
\begin{equation}
    K_j=
    \frac{\|\mathrm{adj}(\lambda_j I-M)\|_F^2}
    {|p'(\lambda_j)|^2},
    \label{eq:D11}
\end{equation}
where $\|\cdot\|_F$ denotes the Frobenius norm.

Writing the characteristic polynomial in terms
of its roots gives
\begin{equation}
    p'(\lambda_j)=
    \prod_{k\neq j}(\lambda_j-\lambda_k).
\end{equation}
Near an EP of order $n$, the coalescing eigenvalues
split as $|\epsilon|^{1/n}$ under a generic
perturbation~\cite{Kato1966,Heiss2012}.
Since $n-1$ eigenvalue differences approach zero,
\begin{equation}
    |p'(\lambda_j)|
    \propto|\epsilon|^{(n-1)/n}.
\end{equation}
The adjugate remains finite and nonzero at the
EPs considered here. Therefore,
\begin{equation}
    K_j\propto\frac{1}{|p'(\lambda_j)|^2}
    \propto|\epsilon|^{-2(n-1)/n},
\end{equation}
giving Eq.~\eqref{eq:Petscaling}.

For the flat mechanical bath, below the EP2,
we have
\begin{equation}
    K=
    \frac{(G_{\mathrm{EP2}}^{\mathrm{Mark}})^2}
    {(G_{\mathrm{EP2}}^{\mathrm{Mark}})^2-G^2}.
    \label{eq:D12}
\end{equation}
Near the EP2, on either side, its leading-order
behaviour is
\begin{equation}
    K\simeq\frac{G_{\mathrm{EP}}}
    {2|G-G_{\mathrm{EP}}|}.
\end{equation}
Using Eq.~\eqref{eq:EP2shift} for $\Lambda\gg\kappa$
and evaluating the above expression at the Markovian
coupling, we obtain Eq.~\eqref{eq:KLorMark}.

\section{Steady state}
\label{app:cooling}

\begin{figure}[t]
    \centering
    \includegraphics[width=\columnwidth]{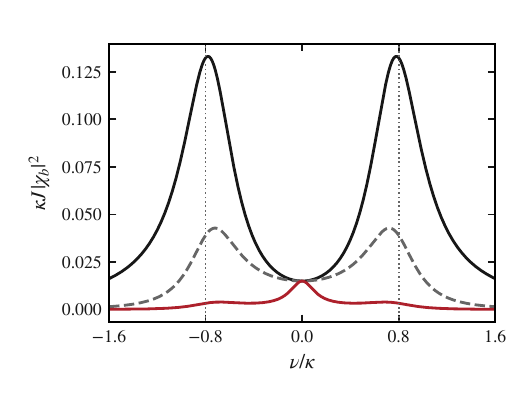}
    \caption{Spectral picture of the cooling,
    Eq.~\eqref{eq:E7}: integrand
    $\kappa J(\omega_m+\nu)|\chi_b(\nu)|^2$
    for $G=0.8\,\kappa$, for the flat bath (black),
    and for the Lorentzian bath with
    $\Lambda=\kappa/2$ (dashed) and
    $\Lambda=\Lambda_3$ (red).
    The dotted lines indicate $\nu=\pm G$,
    near the hybridized mode frequencies.}
    \label{fig:spectral}
\end{figure}

\paragraph*{Moment equations.}
For the covariance matrix
$X_{ij}=\langle v_j^\dagger v_i\rangle$,
where $v=(a,b,c)^T$, we have
\begin{gather}
    \frac{dX}{dt}=MX+XM^\dagger+D,\nonumber\\
    D=\mathrm{diag}(0,0,2\Lambda\nth).
    \label{eq:E1}
\end{gather}
In the steady state, this reduces to the
Lyapunov equation $MX+XM^\dagger+D=0$.
The equations for the diagonal elements are
given by
\begin{align}
    \dot n_a&=-\kappa n_a+J_{ab},\nonumber\\
    \dot n_b&=J_{cb}-J_{ab},\nonumber\\
    \dot n_c&=2\Lambda(\nth-n_c)-J_{cb},
    \label{eq:E2}
\end{align}
where
\begin{gather}
    J_{ab}=2G\,\mathrm{Im}\langle a^\dagger b\rangle,
    \nonumber\\
    J_{cb}=2\alpha\,\mathrm{Im}\langle b^\dagger c\rangle.
\end{gather}
In the steady state, the excitation currents
satisfy
\begin{equation}
    J=\kappa n_a=J_{ab}=J_{cb}
    =2\Lambda(\nth-n_c).
    \label{eq:E3}
\end{equation}
On the red sideband, the equations for the
off-diagonal elements are
\begin{align}
    \frac{\kappa}{2}\langle a^\dagger b\rangle
    &=iG(n_b-n_a)-i\alpha\langle a^\dagger c\rangle,
    \nonumber\\
    \Lambda\langle b^\dagger c\rangle
    &=iG\langle a^\dagger c\rangle+i\alpha(n_c-n_b),
    \nonumber\\
    \left(\frac{\kappa}{2}+\Lambda\right)
    \langle a^\dagger c\rangle
    &=iG\langle b^\dagger c\rangle
    -i\alpha\langle a^\dagger b\rangle.
    \label{eq:E4}
\end{align}

\paragraph*{Steady-state solution.}
Solving Eqs.~\eqref{eq:E3} and~\eqref{eq:E4},
we obtain
\begin{gather}
    \langle a^\dagger b\rangle=\frac{iJ}{2G},
    \qquad
    \langle b^\dagger c\rangle=\frac{iJ}{2\alpha},
    \nonumber\\
    \langle a^\dagger c\rangle=
    \frac{J(\alpha^2-G^2)}
    {G\alpha(\kappa+2\Lambda)}.
    \label{eq:E4b}
\end{gather}
Using $n_a=J/\kappa$ and $\nth-n_c=J/(2\Lambda)$,
we obtain $n_b=JR_b$ and $\nth=JR_{\mathrm{tot}}$,
where
\begin{align}
    R_b&=\frac{1}{\kappa}
    +\frac{\kappa}{4G^2}
    +\frac{\alpha^2-G^2}{G^2(\kappa+2\Lambda)},
    \nonumber\\
    R_{\mathrm{tot}}
    &=R_b+\frac{1}{\Gamma}+\frac{1}{2\Lambda}
    -\frac{\alpha^2-G^2}
    {\alpha^2(\kappa+2\Lambda)}.
    \label{eq:E5}
\end{align}
The ratio $R_b/R_{\mathrm{tot}}$ gives
Eq.~\eqref{eq:coolLor}.
In the Markovian limit $\Lambda\to\infty$,
we recover Eq.~\eqref{eq:coolMark}.

For $G\to\infty$, the leading-order terms are
\begin{equation}
    R_b\sim\frac{2\Lambda}{\kappa(\kappa+2\Lambda)},
    \qquad
    R_{\mathrm{tot}}\sim
    \frac{G^2}{\alpha^2(\kappa+2\Lambda)}.
\end{equation}
Using $\alpha^2=\Gamma\Lambda/2$, we obtain
\begin{equation}
    \frac{n_b}{\nth}
    =\frac{R_b}{R_{\mathrm{tot}}}
    \sim\frac{\Gamma\Lambda^2}{\kappa G^2},
\end{equation}
which gives Eq.~\eqref{eq:coolasym}.

\paragraph*{Spectral picture.}
The same result follows from the response of the
mirror. In the frequency domain, the RWA
Langevin equations on the red sideband give
\begin{gather}
    b(\nu)=\chi_b(\nu)
    \left[
    F(\nu)-\frac{iG\sqrt{\kappa}\,a_{\mathrm{in}}(\nu)}
    {\kappa/2-i\nu}
    \right],\nonumber\\
    \chi_b^{-1}(\nu)=-i\nu+\tilde K(-i\nu)
    +\frac{G^2}{\kappa/2-i\nu}.
    \label{eq:E6}
\end{gather}
The bath enters through the self-energy on the real
frequency axis, with
$\mathrm{Re}\,\tilde K(-i\nu)=J(\omega_m+\nu)/2$.
Since the optical input is the vacuum, only the bath
noise contributes to $n_b$,
\begin{equation}
    n_b=\int\frac{d\nu}{2\pi}\,
    \nth J(\omega_m+\nu)|\chi_b(\nu)|^2.
    \label{eq:E7}
\end{equation}
For strong coupling, $G\gg\kappa,\Lambda$,
$|\chi_b|^2$ has two peaks near $\nu=\pm G$,
the normal-mode splitting~\cite{Dobrindt2008,Groeblacher2009},
each with area close to $1/(2\kappa)$ in the weak
mechanical damping regime. Equation~\eqref{eq:E7}
then gives
\begin{equation}
    \frac{n_b}{\nth}\approx
    \frac{J(\omega_m\pm G)}{\kappa}
    =
    \begin{cases}
        \dfrac{\Gamma}{\kappa},
        &\text{flat bath},\\[8pt]
        \dfrac{\Gamma\Lambda^2}
        {\kappa(G^2+\Lambda^2)},
        &\text{Lorentzian bath}.
    \end{cases}
\end{equation}
This agrees with the weak-damping limit of
Eq.~\eqref{eq:floor} and the asymptotic result in
Eq.~\eqref{eq:coolasym}.
Figure~\ref{fig:spectral} shows this filtering.
For the super-Ohmic bath, we evaluate
Eq.~\eqref{eq:E7} numerically using its corresponding
memory kernel, with the laser retuned to the shifted
mechanical frequency.

\paragraph*{Note.}
Away from the bare red sideband, the cavity contribution
to the inverse susceptibility is replaced by
\begin{equation}
    \frac{G^2}{\kappa/2-i(\nu+\Delta+\omega_m)}.
\end{equation}

\end{document}